\documentclass[conference]{IEEEtran}
\IEEEoverridecommandlockouts

\usepackage{cite}
\usepackage{amsmath,amssymb,amsfonts}
\usepackage{algorithmic}
\usepackage{graphicx}
\usepackage{color}
\usepackage{textcomp}
\usepackage{xcolor}
\usepackage{url}
\usepackage{booktabs}
\usepackage{multirow}
\usepackage{algorithm,algorithmic}
\usepackage{placeins}
\def\BibTeX{{\rm B\kern-.05em{\sc i\kern-.025em b}\kern-.08em
    T\kern-.1667em\lower.7ex\hbox{E}\kern-.125emX}}

\newcommand{\code}[1]{\texttt{#1}}

\begin{document}

\title{Performance Evaluation of Multiple-Precision Floating-Point Basic Linear Algebra Computations Optimized for Arm CPUs
\thanks{This work was supported by JSPS KAKENHI Grant Number 26K14846.}
}

\author{\IEEEauthorblockN{Tomonori Kouya}
\IEEEauthorblockA{\textit{Dept. of Science and Engineering} \\
\textit{Otemon Gakuin University}\\
Ibaraki, Osaka, Japan \\
ORCID: 0000-0003-0178-5519}
}

\maketitle

\begin{abstract}
Efficient computation on modern hardware, including CPUs and GPUs, requires
effective use of parallel features such as SIMD instructions and multiple
cores. On Arm CPUs, Arm Neon and SVE2 can be used to accelerate basic linear
algebra computations. This paper demonstrates how IEEE binary32- and
binary64-based multi-component-type multiple-precision arithmetic can be
accelerated with Arm SIMD instructions through benchmark tests on three Arm
CPUs -- Cortex-X925, Snapdragon X Plus (Oryon), and Cortex-A76 -- and compares
the results with those obtained on x86 CPUs. The branch-free
extended-precision algorithms of Zhang and Aiken are key to enabling fully
vectorized implementations, because they contain no data-dependent conditional
branches. Two of the three machines do not support SVE, and on the third the
SVE vector length is equal to Neon's $128$ bits, suggesting that Neon is the
more practical SIMD target. We also show that the benefit of
switching to a fused multiply-add depends on architectural factors beyond
SIMD width alone.
As one application, we demonstrate that the optimized basic linear algebra
computations accelerate a direct solver: LU decomposition and
forward/backward substitution are accelerated by up to $18.0$ and $11.1$
times, respectively, on three Arm CPUs while preserving the order of the
numerical error.
\end{abstract}


\section{Introduction}

Arm CPUs are widely used from smartphones and embedded devices to HPC and
AI servers, and, like x86 CPUs, provide SIMD instructions that can be used to
accelerate basic linear algebra computations.

Multi-component-type (or multi-term-type) multiple-precision arithmetic is
based on Dekker's error-free transformation (EFT)
technique~\cite{dekker} and is widely used in libraries such as the QD
library \cite{qd}. In this scheme, a multiple-precision number is
represented as an unevaluated sum of two, three, or four IEEE~754 binary
floating-point numbers. When the underlying format is binary64, we obtain
double-double (DD), triple-double (TD), and quadruple-double (QD)
arithmetic; when it is binary32, we obtain the corresponding double-single
(DS), triple-single (TS), and quadruple-single (QS) arithmetic.

Because every component is a native floating-point number, this arithmetic is
well suited to SIMD vectorization. Classical multi-component algorithms,
however, contain data-dependent conditional branches in their renormalization
steps, which makes straightforward SIMD vectorization difficult. Zhang and
Aiken recently proposed high-performance
branch-free (BF) algorithms for extended-precision floating-point
arithmetic \cite{branch_free_2025} together with an automatic verification
method for floating-point accumulation networks
\cite{automatic_verification_2025}. We have confirmed that applying these
BF algorithms to binary64-based TD and QD arithmetic improves performance
\cite{kouya_iccsa2026}, and we have also derived and evaluated a
branch-free fused multiply-add (FMA) for the same number types
\cite{kouya_bffma}.

In this paper, we extend that work in two directions. First, we implement
binary32-based DS, TS, and QS arithmetic and the corresponding complex
arithmetic on Arm Neon and SVE2, and we evaluate AXPY, matrix-vector
multiplication, and matrix multiplication on three Arm CPUs; x86\_64
AVX2/AVX-512 results are included for comparison. Second, as an application to
a real solver, we apply the branch-free FMA and its vector version to a direct
method, namely LU decomposition with partial pivoting and forward/backward
substitution, for all six real precisions, and we evaluate both its speed and
its numerical accuracy, including on ill-conditioned problems.

The algorithms presented here are implemented in the BNCmatmul library
\cite{bncmatmul}; the details are omitted here for lack of space.

\section{Branch-free multi-component arithmetic}
\label{sec:bf}

The building blocks of multi-component arithmetic are the error-free
transformations QuickTwoSum, TwoSum, and TwoProd \cite{dekker,qd}. Under
their respective preconditions, these transformations return the rounded
result of a floating-point addition or multiplication together with its
exact rounding error, and each consists solely of unconditional
floating-point operations, costing $3$, $6$, and $2$ operations,
respectively, the last one under the assumption that a hardware FMA is
available.

Double-word (DW) addition and multiplication as defined in the QD library
\cite{qd} are already branch-free and are used as they are. For triple-word
(TW) and quadruple-word (QW) addition and multiplication we use the
branch-free algorithms of Zhang and Aiken \cite{branch_free_2025}. What
matters for the present paper is that these algorithms (i)~contain no
conditional branches and (ii)~require fewer operations than the classical
renormalization-based algorithms. Table~\ref{tab:opcount} summarizes the
number of native floating-point operations needed for one accumulated
multiply-add $z = a\times b + c$.

\begin{table}[htb]
\centering
\caption{Theoretical operation count for one accumulated multiply-add
$z = a\times b + c$ (a fused FMA counted as one), and the relative error
bounds of the branch-free FMA \cite{kouya_bffma}. $u$ is the unit roundoff of
the underlying binary format. The renormalization of the classical TW and QW
implementations contains value-dependent branches, so its cost is not a fixed
operation count.}
\label{tab:opcount}
\footnotesize
\setlength{\tabcolsep}{4pt}
\begin{tabular}{lrrr}
\toprule
Implementation & DW & TW & QW \\
\midrule
Classical (Q, mul${}+{}$add)  & 20 & $\sim$125$^{*}$ & $\sim$162$^{*}$ \\
BF (mul${}+{}$add)            & 29 & 96 & 209 \\
Fused multiply-add (proposed) & 17 & 72 & 176 \\
\midrule
Ratio BF/FMA                  & 1.71 & 1.33 & 1.19 \\
\midrule
FMA relative error bound      & $35u^2$ & $187u^3$ & $822u^4$ \\
\bottomrule
\end{tabular}

\smallskip
{\footnotesize $^{*}$not a fixed count, because of the branches in the
renormalization pass.}
\end{table}

For the direct method in Section~\ref{sec:direct} we additionally use a
branch-free multiple-precision FMA, $\mathrm{fma}(a,b,c) = a\times b + c$,
computed as a single fused network instead of a multiplication followed by
an addition \cite{kouya_bffma}. Because only one renormalization pass is
needed instead of two, the operation count is reduced to $1/1.71$, $1/1.33$ and
$1/1.19$ of that for branch-free multiplication-plus-addition for DW, TW and
QW, respectively (Table~\ref{tab:opcount}); in addition, eliminating one
intermediate rounding can improve accuracy.

\section{SIMD implementation and its limits}
\label{sec:simd}

All kernels were implemented for five backends: a scalar fallback,
Arm Neon, Arm SVE2, x86\_64 AVX2, and x86\_64 AVX-512, for the six real
precisions DD, TD, QD, DS, TS, QS and their complex counterparts. Since the
BF algorithms have no branches, each scalar network maps one-to-one onto the
corresponding vector instruction sequence, with the $k$ components of a
multi-component number held in $k$ separate vector registers
(component-wise, structure-of-arrays layout).

To understand why binary32-based types benefit most, we examined the
latency and throughput of the relevant SIMD floating-point instructions on
the evaluation machines. On the x86 machine, packed single (f32) and packed
double (f64) \code{VADD}/\code{VMUL}/\code{VFMADD} have exactly the same
latency ($3$/$4$/$4$ cycles for AVX-512) and the same reciprocal throughput
($0.5$ cycle) \cite{uopsinfo}, and AVX2 differs from AVX-512 only in the
number of lanes ($8$ versus $16$ for f32, $4$ versus $8$ for f64). On Arm,
\code{FADD}/\code{FMUL}/\code{FMLA} likewise have identical latency
($2$/$3$/$4$ cycles) and throughput for \code{.4S} and \code{.2D}
\cite{olympus_swog}.

Consequently the advantage of binary32-based multi-component types does not
come from a shorter instruction latency but purely from the number of
components that fit in one vector register.
DS, TS, and QS execute exactly the same number of EFT primitives as the
corresponding DD, TD, and QD, so the doubled lane count provides greater
potential SIMD throughput, particularly on AVX-512, where f32 provides $16$
lanes.

On the Arm side, however, the Cortex-X925 implements SVE with a $128$-bit
vector length and six $128$-bit FP/ASIMD pipelines \cite{olympus_swog}.
SVE2 therefore has no width advantage over Neon, and f32 gives only four
lanes in both cases. This is the structural reason why the Neon and SVE2
results reported below are close to each other, and why Neon frequently
matches or beats SVE2.

Moreover, of the three Arm CPUs evaluated here, only the Cortex-X925 has SVE at
all: neither the Snapdragon X Plus (Oryon) nor the Cortex-A76 implements it
(Table~\ref{tab:machines}). That is, two of the three Arm machines evaluated
here do not support SVE, and on the third the SVE vector length is equal to
Neon's $128$ bits. These results suggest that Neon is the more practical SIMD
target for accelerating multi-component multiple-precision arithmetic on Arm.

\section{Benchmark of basic linear algebra computations}
\label{sec:benchmark}

We use three Arm CPUs and, for comparison, one x86\_64 machine
(Table~\ref{tab:machines}).

\begin{table}[htb]
\centering
\caption{Evaluation environment. The presence or absence of SVE was checked
on each machine through \code{/proc/cpuinfo}.}
\label{tab:machines}
\footnotesize
\setlength{\tabcolsep}{3pt}
\begin{tabular}{llll}
\toprule
 & CPU & SVE & OS / GCC \\
\midrule
Spark  & Cortex-X925 $3.9$\,GHz $\times10$      & SVE2         & Ubuntu 24.04 \\
       & + Cortex-A725 $\times10$ (GB10)        & ($128$\,bit) & GCC 13.3.0 \\
Oryon  & Snapdragon X Plus X1P-42-100          & none         & Ubuntu 24.04 \\
       & $3.24$\,GHz $\times8$                  &              & (WSL2) / 13.3.0 \\
RasPi  & Raspberry Pi 5, BCM2712               & none         & Debian 12 \\
       & Cortex-A76 $2.4$\,GHz $\times4$        &              & GCC 12.2.0 \\
\midrule
x86    & Xeon Gold 6526Y $3.9$\,GHz $\times2$   & ---          & Ubuntu 24.04 \\
       & ($32$ cores, Emerald Rapids)          &              & GCC 13.3.0 \\
\bottomrule
\end{tabular}
\end{table}

Spark has $128$\,GB of LPDDR5X unified memory and the x86 machine $1$\,TB of
RAM. RasPi is thermally constrained: during the measurement its clock stayed
at $1.1$\,GHz against a nominal $2.4$\,GHz (constant for $97\%$ of the run).
We therefore never compare absolute execution times for RasPi against the
other machines and use only its speedup ratios.

The Neon backend is compiled with \code{-mcpu=cortex-a76} on all three
machines. All three therefore use the same instruction selection, so the
measured differences primarily reflect the microarchitecture rather than the
code generator. Note that GCC 13.3 does not support \code{-mcpu=oryon-1}.

All measurements are single-thread. In the figures, bars show the
execution time on the logarithmic left axis and lines show the speedup over
the serial implementation and the ratio between the two SIMD backends on
the right axis. The lines are broken between QD and float so that the binary64-based and binary32-based series are not
misread as one continuous precision series. Dense kernels are evaluated at
a small size $N=128$ and a large size $N=1024$.

\subsection{AXPY and dense kernels}

The three kernels are AXPY ($\mathbf{y} \leftarrow \alpha \mathbf{x} + \mathbf{y}$),
the matrix-vector product ($\mathbf{y} \leftarrow A \mathbf{x}$), and the
matrix product ($C \leftarrow A B$) for $N$-dimensional vectors and $N \times N$
matrices whose entries are held in the multi-component format of this paper.

\begin{figure*}[!t]
\centering
\includegraphics[width=0.32\textwidth,trim=0 7 0 7,clip]{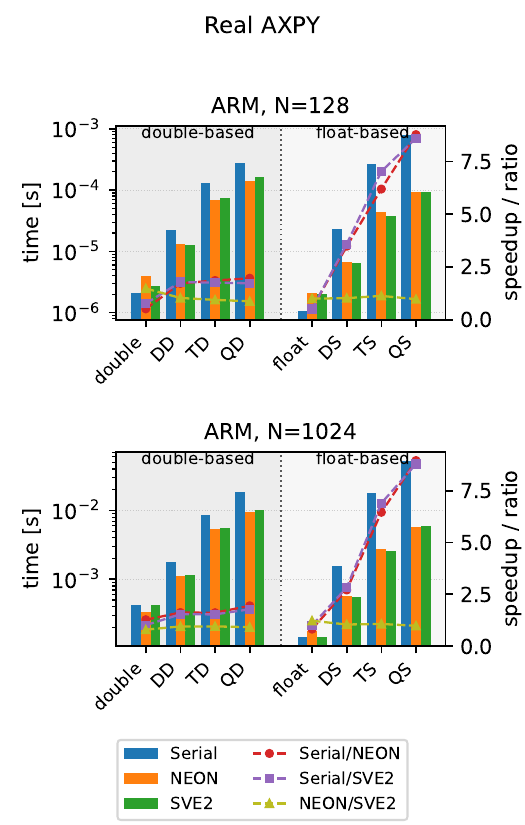}\hfill
\includegraphics[width=0.32\textwidth,trim=0 7 0 7,clip]{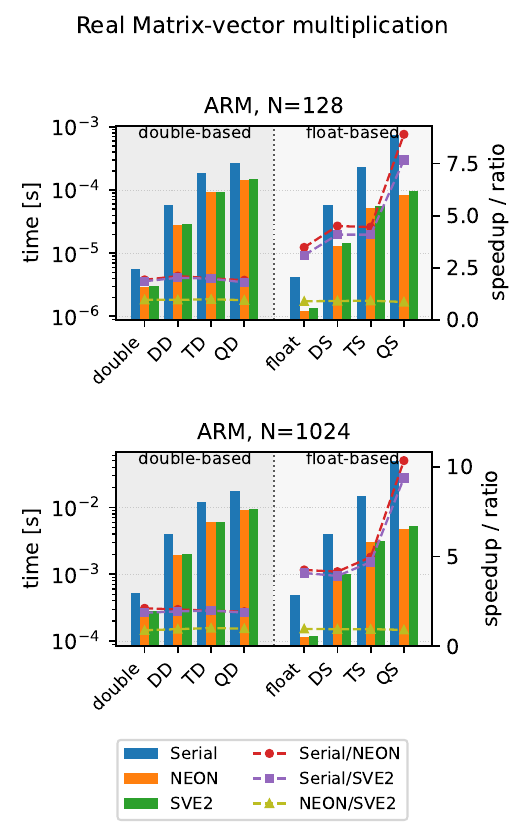}\hfill
\includegraphics[width=0.32\textwidth,trim=0 7 0 7,clip]{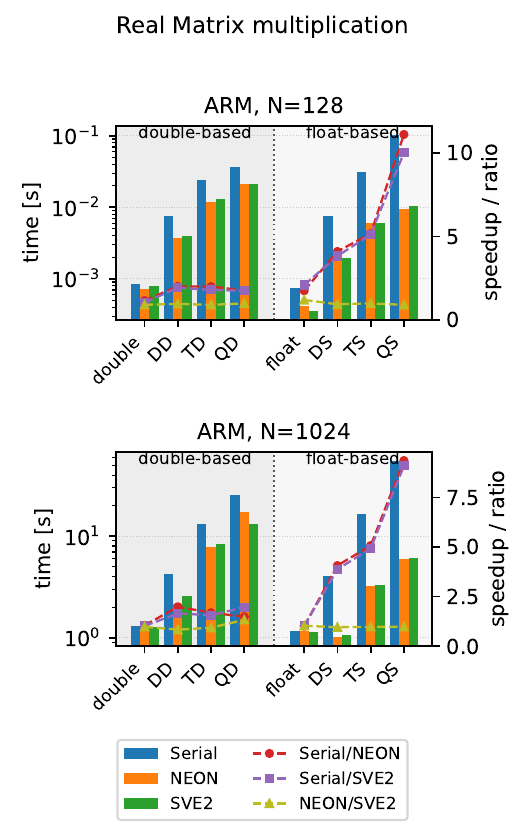}
\caption{Real AXPY (left), matrix-vector multiplication (center), and
matrix multiplication (right) on Spark: $N=128$ (upper) and $N=1024$
(lower) in each panel.}
\label{fig:real-arm}
\end{figure*}

AXPY performs a single multiply-add per element and is therefore memory bound,
so it is sensitive not only to the utilization of the arithmetic units but
also to the load/store width and the data layout. Fig.~\ref{fig:real-arm}
(left) shows the real AXPY results on Spark. QS with
Neon reaches $8.76$ and $8.95$ times the serial implementation at $N=128$
and $N=1024$; on x86, TS with AVX-512 reaches $35.40$ and $44.77$ times
(Table~\ref{tab:summary}).
For native double and float, the amount of arithmetic per element is so
small that the SIMD overhead and the memory bandwidth dominate.

Matrix-vector multiplication (Fig.~\ref{fig:real-arm}, center) has a larger
arithmetic intensity but reads the dense matrix only once, so the cache
hierarchy and the access pattern matter. On Arm, QS with Neon reaches
$8.90$ times at $N=128$ and $10.35$ times at $N=1024$; on x86 the best
figures are $12.99$ times (QS, AVX2) and $25.47$ times (QS, AVX-512). At
$N=128$, the fixed cost of function calls and loop control is relatively
large, whereas at $N=1024$ the gain of vectorization becomes clear for the
multi-component precisions.

For matrix multiplication we used the plain triple loop
(Fig.~\ref{fig:real-arm}, right). On Arm, QS with Neon reaches $11.10$
times at $N=128$ and $9.36$ times at $N=1024$; on x86 the corresponding
values are $9.34$ times (QS, AVX2) and $6.01$ times (QS, AVX-512). At $N=1024$, the
performance is governed by the memory hierarchy, the absence of blocking,
and the number of temporaries required by multi-component arithmetic, so
the relative gain decreases.

Complex kernels exhibit the same trend but have a higher arithmetic density
per element, so the multi-component complex types (CDS, CTS, CQS and
CDD, CTD, CQD) show even larger gains; the peak values are collected in
Table~\ref{tab:summary}.

\begin{table*}[!t]
\centering
\caption{Maximum speedup over the serial implementation for each benchmark
on x86 and on the three Arm machines. Each cell shows ``speedup (fastest
precision series)''; for x86 the SIMD backend is also given (``512'' denotes
AVX-512), while the backend is Neon in every Arm case. All kernels use the
branch-free arithmetic of the released library.}
\label{tab:summary}
\footnotesize
\setlength{\tabcolsep}{2.5pt}
\begin{tabular}{ll r@{~}l r@{~}l r@{~}l r@{~}l r@{~}l r@{~}l r@{~}l r@{~}l}
\toprule
\multirow{2}{*}{Operation} & \multirow{2}{*}{Type} & \multicolumn{4}{c}{x86 (Emerald Rapids)} & \multicolumn{4}{c}{Spark (X925)} & \multicolumn{4}{c}{Oryon (X1P-42)} & \multicolumn{4}{c}{RasPi (A76)} \\
 & & \multicolumn{2}{c}{$N{=}128$} & \multicolumn{2}{c}{$N{=}1024$} & \multicolumn{2}{c}{$N{=}128$} & \multicolumn{2}{c}{$N{=}1024$} & \multicolumn{2}{c}{$N{=}128$} & \multicolumn{2}{c}{$N{=}1024$} & \multicolumn{2}{c}{$N{=}128$} & \multicolumn{2}{c}{$N{=}1024$} \\
\midrule
\multirow{2}{*}{AXPY} & real & 35.40 & (TS, 512) & 44.77 & (TS, 512) & 8.76 & (QS) & 8.95 & (QS) & 9.36 & (QS) & 9.98 & (QS) & 6.01 & (QS) & 7.81 & (QS) \\
 & complex & 13.97 & (CQS, 512) & 5.08 & (CQS, AVX2) & 7.12 & (CQS) & 3.13 & (CQS) & 9.08 & (CQS) & 6.17 & (CQS) & 5.86 & (CTS) & 5.79 & (CQS) \\
\midrule
\multirow{2}{*}{Mat.-vec. mult.} & real & 12.99 & (QS, AVX2) & 25.47 & (QS, 512) & 8.90 & (QS) & 10.35 & (QS) & 8.45 & (QS) & 9.32 & (QS) & 7.25 & (QS) & 7.87 & (QS) \\
 & complex & 13.26 & (CQS, AVX2) & 16.69 & (CQS, 512) & 9.05 & (CQS) & 7.40 & (CQS) & 8.50 & (CQS) & 8.58 & (CQS) & 7.62 & (CQS) & 6.75 & (CQS) \\
\midrule
\multirow{2}{*}{Mat. mult.} & real & 9.34 & (QS, AVX2) & 6.01 & (QS, 512) & 11.10 & (QS) & 9.36 & (QS) & 10.35 & (QS) & 5.59 & (QS) & 8.39 & (QS) & 6.12 & (TS) \\
 & complex & 9.66 & (CQS, AVX2) & 5.97 & (CQS, 512) & 11.06 & (CQS) & 9.59 & (CQS) & 10.59 & (CQS) & 6.08 & (CQS) & 7.59 & (CQS) & 5.92 & (CTS) \\
\bottomrule
\end{tabular}
\end{table*}

Table~\ref{tab:summary} collects the peak speedups on x86 and on the three
Arm machines; on x86 they are dominated by the binary32-based
multi-component types on AVX-512.

\subsection{Comparison across three Arm machines}
\label{sec:three-arm}

Table~\ref{tab:summary} also gives the peak speedups at $N=128$ and $N=1024$
for the three Arm CPUs. On all three the fastest series are QS and CQS, the
binary32-based four-component types, so the conclusion that the
binary32-based multi-component types are favorable does not depend
on a particular microarchitecture. The absolute level of the speedup was
Spark $\approx$ Oryon $>$ RasPi. All measurements are single-core and
single-thread, so this ordering reflects the SIMD execution capability and the
memory hierarchy of one core, not the number of cores.

\subsection{Speedup from the fused FMA}
\label{sec:fma-blas}

All results above use the branch-free multiplication and addition of the
released library. Table~\ref{tab:fmagain} gives the speedup obtained when the
same kernels are switched to the fused FMA of Section~\ref{sec:bf}. Based
solely on the operation counts, the idealized speedup factors would be
$1.71$, $1.33$, and $1.19$ for DW, TW, and QW, respectively
(Table~\ref{tab:opcount}).

Every SIMD kernel used here, including the fused FMA on all four SIMD
backends, was checked to agree with the scalar reference bit-for-bit
($2\times10^5$ trials per precision, zero mismatches): vectorization itself does not
change the computed results.

\begin{table*}[tb]
\centering
\caption{Speedup of the fused FMA over the branch-free
multiplication${}+{}$addition of the released library, $N=512$. The backend is
Neon for Spark/Oryon/RasPi and AVX2 / AVX-512 for x86. A value below $1$ means
the fused FMA is the slower of the two.}
\label{tab:fmagain}
\footnotesize
\setlength{\tabcolsep}{4pt}
\begin{tabular}{lrrrrr rrrrr rrrrr}
\toprule
\multirow{2}{*}{Prec.} & \multicolumn{5}{c}{AXPY} & \multicolumn{5}{c}{Matrix-vector} & \multicolumn{5}{c}{Matrix-matrix} \\
\cmidrule(lr){2-6}\cmidrule(lr){7-11}\cmidrule(lr){12-16}
 & Spark & Oryon & RasPi & AVX2 & 512 & Spark & Oryon & RasPi & AVX2 & 512 & Spark & Oryon & RasPi & AVX2 & 512 \\
\midrule
DD & 1.04 & 1.09 & 1.20 & 1.31 & 1.27 & 0.97 & 1.01 & 1.04 & 1.33 & 1.40 & 0.99 & 1.02 & 1.07 & 1.12 & 1.13 \\
TD & 1.39 & 1.57 & 1.42 & 1.41 & 0.82 & 1.10 & 1.13 & 1.54 & 0.84 & 1.12 & 1.12 & 1.14 & 1.27 & 0.84 & 1.31 \\
QD & 1.47 & 1.36 & 1.34 & 1.83 & 1.29 & 0.96 & 0.83 & 1.27 & 1.27 & 1.12 & 1.18 & 1.03 & 1.00 & 1.09 & 1.18 \\
DS & 1.21 & 1.11 & 1.29 & 0.68 & 1.00 & 0.97 & 1.03 & 1.04 & 0.97 & 0.99 & 0.99 & 1.01 & 1.10 & 1.15 & 1.01 \\
TS & 1.97 & 1.92 & 1.69 & 2.12 & 1.08 & 1.13 & 1.15 & 1.46 & 1.16 & 1.10 & 1.15 & 1.16 & 1.46 & 1.37 & 1.22 \\
QS & 1.43 & 1.39 & 1.11 & 0.93 & 1.29 & 0.94 & 0.85 & 1.22 & 1.23 & 1.08 & 1.01 & 0.83 & 1.15 & 1.28 & 1.18 \\
\midrule
CDD & 1.04 & 1.02 & 1.01 & 1.01 & 0.78 & 1.17 & 1.03 & 1.03 & 1.00 & 0.79 & 1.03 & 1.02 & 1.10 & 1.10 & 1.08 \\
CTD & 1.00 & 1.01 & 1.00 & 1.02 & 0.60 & 1.06 & 1.07 & 1.34 & 1.09 & 1.05 & 1.13 & 1.15 & 1.41 & 1.36 & 1.23 \\
CQD & 1.01 & 1.01 & 1.01 & 0.69 & 0.62 & 0.99 & 0.86 & 1.21 & 1.17 & 0.92 & 1.17 & 0.75 & 0.97 & 1.16 & 1.14 \\
CDS & 1.06 & 1.01 & 1.00 & 1.41 & 1.01 & 1.13 & 1.02 & 1.01 & 1.00 & 1.00 & 1.03 & 1.01 & 1.18 & 1.13 & 1.00 \\
CTS & 1.03 & 1.00 & 1.01 & 0.74 & 1.00 & 1.19 & 1.12 & 1.37 & 0.78 & 1.05 & 1.15 & 1.13 & 1.47 & 1.00 & 1.22 \\
CQS & 1.03 & 1.00 & 1.00 & 1.36 & 1.02 & 1.00 & 0.84 & 1.19 & 1.15 & 1.06 & 1.04 & 0.84 & 1.12 & 1.26 & 1.24 \\
\bottomrule
\end{tabular}
\end{table*}

Overall, the fused FMA provides speedups of approximately $1$--$2$ times,
although these gains generally fall short of those suggested by the operation
counts. The three-component types (TD, TS, CTD, CTS) speed up consistently, by
roughly $1.0$--$1.5$ times on the matrix-vector and matrix-matrix products,
whereas the two-component types (DD, DS) remain at about $1.0$ on all three Arm
machines despite an operation-count ratio of $1.71$; the DW-FMA requires only
$17$ operations, so loads and stores dominate.

The four-component types (QD, QS, CQD, CQS) are the most intricate case. On the
matrix-vector product the fused FMA is slower on Spark and Oryon, at
$0.83$--$1.00$, yet on RasPi it reaches $1.19$--$1.27$, and on x86 it reaches
$1.15$--$1.27$ with AVX2 and $0.92$--$1.12$ with AVX-512. Being a single
network, the fused FMA has a longer dependency chain than a multiplication
followed by an addition, and there are evidently conditions under which the
cost of the longer dependency chain outweighs the benefit of the reduced
operation count. SIMD width alone does not identify them:
RasPi (Neon, $128$ bit) and AVX-512 ($512$ bit) both exceed $1$, whereas the
$128$-bit Spark and Oryon fall below unity. Separating the contributions
of execution-unit width, pipeline count, out-of-order window and register file
is left as future work.

\section{Application to the direct method}
\label{sec:direct}

\begin{figure*}[tb]
\centering
\includegraphics[width=0.8\textwidth]{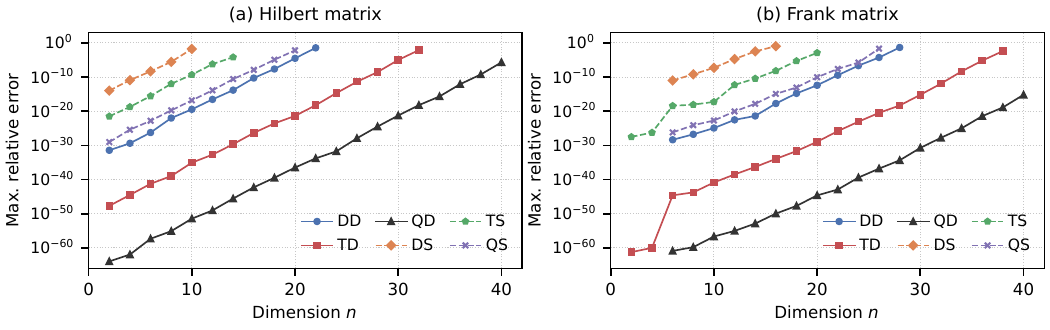}
\caption{Maximum relative error of \code{LUdecompPM}+\code{SolveLSPM} with
the branch-free FMA (serial) for ill-conditioned matrices. Errors greater
than $1$ are omitted, as are exactly zero errors (exact solutions), which
cannot be shown on the logarithmic axis.}
\label{fig:illcond}
\end{figure*}

We now apply the same machinery to a complete solver, namely LU
decomposition with partial pivoting and forward/backward substitution, for
all six real precisions on the three Arm machines. We solve a linear system
$A\mathbf{x} = \mathbf{b}$ with a dense real $n \times n$ matrix $A$ and
an $n$-dimensional real vector $\mathbf{b}$: we factor $PA = LU$, where $P$ is a permutation matrix, $L$ is unit lower triangular, and $U$ is upper triangular, and
then solve $L\mathbf{y} = P\mathbf{b}$ and $U\mathbf{x} = \mathbf{y}$ in turn.
              
\subsection{Fusing the trailing submatrix update}

The dominant $\frac{2}{3}n^3$ term of LU decomposition is the update of the
trailing submatrix at stage $i$,
\begin{equation}
a_{jk} \leftarrow a_{jk} - a_{ji}\, a_{ik}, \qquad j,k = i+1,\ldots,n .
\label{eq:update}
\end{equation}
The conventional implementation evaluates a multiple-precision product
$t \leftarrow a_{ji} a_{ik}$ and a multiple-precision subtraction
$a_{jk} \leftarrow a_{jk} - t$, renormalizing twice. Because negating a
multi-component number is exact (each component is negated), \eqref{eq:update}
can be rewritten without any additional rounding error as
\begin{equation}
a_{jk} \leftarrow \mathrm{fma}(-a_{ji},\, a_{ik},\, a_{jk}),
\label{eq:fma}
\end{equation}
which the branch-free FMA evaluates as one fused network. The scalar
$-a_{ji}$ is negated once per row and broadcast to all SIMD lanes, so its
cost is negligible; $a_{ik}$ and $a_{jk}$ are contiguous along a row, so the
whole update is one vector FMA per lane group.

\subsection{Row-wise reconstruction of the substitution}

Backward substitution
$x_i \leftarrow ( y_i - \sum_{j>i} u_{ij} x_j ) / u_{ii}$
is a dot product along a row of $U$, contiguous in row-major storage, and is
therefore directly vectorizable. The conventional forward substitution,
however, is an AXPY-type update along a column of $L$ (stride equal to the
row length), which vectorizes poorly. We therefore reformulate it as the
row-wise dot product $y_j \leftarrow b_j - \sum_{i<j} \ell_{ji}\, y_i$, so
that both substitutions share one dot-product kernel per precision. The
kernel accumulates $W$ lane-wise partial sums with the vector fused FMA
($W$ being the number of SIMD lanes), handles the remainder with the scalar
branch-free FMA, reduces the partial sums horizontally with
multiple-precision additions, and subtracts the total from the right-hand
side once. The complete-pivoting variant accesses both rows and columns
through permutation arrays and is left scalar.

Because the lane splitting changes the summation order, the result is not
bit-identical to the conventional implementation, but each partial sum is
accumulated with the fused FMA and thus avoids the intermediate rounding of a
separate multiplication and addition. All new paths are guarded by the
compile-time switch \code{BNC\_USE\_NEW\_FMA}; with the switch off, the
\code{.text} section of the generated objects is bit-identical to that of the
original sources, i.e.\ the default behavior is unchanged.

\subsection{Accuracy}
\label{sec:accuracy}

We first solved $A\mathbf{x}=\mathbf{b}$ for a diagonally dominant dense matrix with a known
solution in all $36$ configurations (six precisions $\times$ three
backends $\times$ FMA on/off). DD, TD, QD, TS, and QS reproduced the exact
solution, and DS gave errors of order $10^{-13}$, consistent with its unit
roundoff $u^2 \approx 3.6\times 10^{-15}$ times the dimension.

For a dimension-$64$ uniform random matrix on $[-1,1]$, for which
pivoting actually occurs, the new FMA version was equal to or better than
the conventional one for every DS variant, e.g.\ $2.0\times10^{-12}$ versus
$8.1\times10^{-12}$ for partial pivoting and $3.9\times10^{-12}$ versus
$7.1\times10^{-12}$ for complete pivoting.

Fig.~\ref{fig:illcond} shows the maximum relative error for two classical
ill-conditioned families, the Hilbert matrix \cite{higham2002}
($a_{ij} = 1/(i+j-1)$, $\kappa_\infty \approx 2.3\times10^{59}$ at $n=40$) and
the Frank matrix \cite{frank1958,higham1995testmat}
($\kappa_\infty \approx 3.4\times10^{49}$ at $n=40$). The coefficients and
the right-hand side were
generated in QD arithmetic and rounded to the working precision, so the
FMA and non-FMA versions solve exactly the same matrix, and the errors were
also evaluated in QD arithmetic so that errors far below binary64 could be
measured. Over a dynamic range of about $60$ decades the error follows the
expected $O(\kappa_\infty(A)\,u)$ behavior for every precision, and the
dimension at which accuracy is lost agrees between the FMA and the
conventional version to within two dimensions.

The constant factor in that growth does differ. The error bounds
of the branch-free FMA, $35u^2$, $187u^3$, and $822u^4$
(Table~\ref{tab:opcount}), are larger than those of a separate
multiplication and subtraction, and for the Frank matrix, whose entries are
exactly representable, this constant is directly visible: for QS the new
version was up to two or three decades less accurate at some dimensions.
Conversely, for well-conditioned random matrices with pivoting the new
version was more accurate. The difference is thus a problem-dependent
constant factor; the order of the error and the breakdown dimension are
unchanged, and the switch can be turned off when the constant matters.

\subsection{Performance}

The kernels were timed on the three Arm machines of
Section~\ref{sec:benchmark} with \code{-O3} \code{-ffp-contract=off}
(\code{-mcpu=cortex-a76} for Neon on all three, \code{-mcpu=neoverse-v2} for
SVE2), single core, repeating each measurement until the accumulated time
exceeded $0.2$\,s. Only the translation units of the decomposition and the
substitution were recompiled with \code{-DBNC\_USE\_NEW\_FMA}, so the
comparison isolates the target kernels.

\begin{figure}[!t]
\centering
\includegraphics[width=0.75\linewidth]{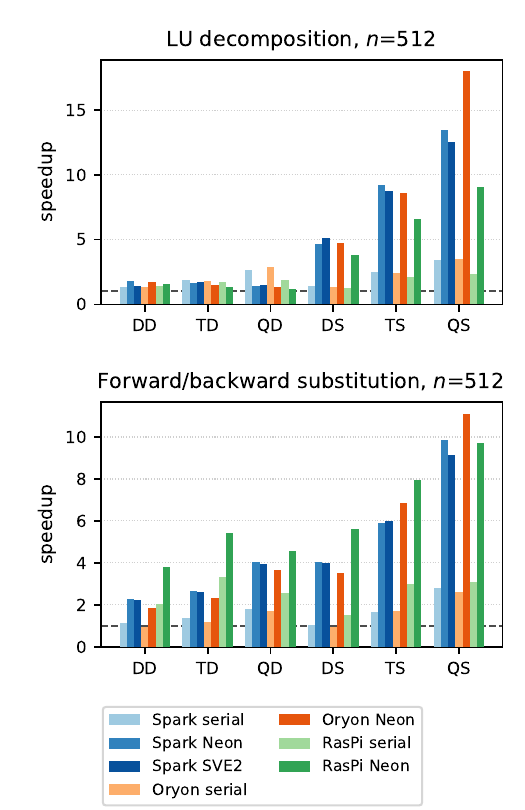}
\caption{Speedup of the direct method by the branch-free FMA and SIMD
vectorization over the released library (three Arm machines, $n=512$, single
core). The dashed line marks unity.}
\label{fig:lu-speedup}
\end{figure}

Fig.~\ref{fig:lu-speedup} shows the speedup at $n=512$. In contrast to the
basic linear algebra computations of Section~\ref{sec:fma-blas}, all three
machines show an overall performance improvement across the six precisions;
only a few substitution cases fall slightly below unity. The peaks are $18.00$ (QS, Neon)
on Oryon, $13.51$ on Spark and $9.09$ on RasPi for the decomposition, and
$11.10$, $9.85$, and $9.72$ for the substitution. In absolute terms, QS
decomposition with Neon on Spark drops from $2.227$\,s to $0.165$\,s and its
substitution from $16.39$\,ms to $1.51$\,ms.

The gain is larger than for the basic linear algebra computations because, for the
binary32-based precisions whose LU decomposition and substitution had
previously been scalar only, the effects of vectorization (twice as many f32
lanes) and of the fused FMA compound each other: LU decomposition becomes
$3.8$--$5.1$ times faster for DS, $6.6$--$9.2$ for TS, and $9.1$--$18.0$ for QS.
For the binary64-based precisions the LU update was already vectorized, so the
gain is that of the reduced operation count, $1.2$--$1.8$ times, while the
substitution, which was scalar before, gains $1.9$--$5.4$ times with Neon. In
serial execution, where only the fused FMA contributes, QD benefits most
($1.9$--$2.9$ times for LU), since the renormalization cost of a separate
multiplication and subtraction grows with the number of components.

The speedup of the substitution is smaller than that of the decomposition
because it is an $O(n^2)$, nearly bandwidth-bound operation with a relatively
large fixed cost for short dot products; the ratio improves with $n$. As
predicted in Section~\ref{sec:simd}, Neon and SVE2 are nearly equal on Spark,
and Oryon and RasPi, which lack SVE, reach the same level: the acceleration
does not depend on the presence of SVE.

\FloatBarrier
\section{Conclusion}
\label{sec:conclusion}

We implemented branch-free multi-component multiple-precision arithmetic
for the binary64-based DD, TD, QD and the binary32-based DS, TS, QS series
and their complex counterparts on Arm Neon/SVE2 and x86\_64 AVX2/AVX-512.
For dense kernels the binary32-based types gave the largest gains, up to
$44.8$ times with AVX-512 and $11.1$ times with Neon, owing to the doubled
lane count of f32 rather than to instruction latency; this held on all three
Arm CPUs, two of which lack SVE while the third has a $128$-bit SVE vector,
suggesting that Neon is currently the more practical SIMD target for the Arm
CPUs considered here. The gain from the fused FMA
depended strongly on the precision and the machine (Table~\ref{tab:fmagain}):
a certified reduction in the operation count does not necessarily shorten
the execution time, and the conditions under which it does are not explained
by SIMD width alone. Applied to the direct method, the fused FMA with
vectorization made all six precisions faster on all three machines, by up to
$18.0$ times for LU decomposition and $11.1$ times for the substitution,
independently of SVE, while the order of the numerical error and the
breakdown dimension for ill-conditioned matrices were unchanged.

Future work includes extending the fused FMA to blocked and OpenMP-parallel
LU, identifying why the four-component fused FMA fails to deliver its
operation-count ratio on some machines, and benchmarking the SVE2 code on
machines with a different vector length.


\end{document}